%% file: main.tex
\documentclass[aps,prd,reprint,groupedaddress,nofootinbib,amsmath,amssymb,floatfix,showkeys]{revtex4-2}

\usepackage[T1]{fontenc}
\usepackage{amsthm,booktabs,graphicx,xcolor}
\usepackage{microtype}
\usepackage[hidelinks]{hyperref}
\graphicspath{{figures/}}

\newcommand{\papertitle}{Beyond class labels: Rich generator supervision for collider foundation models}
\newcommand{\paperaffiliation}{School of Physics and State Key Laboratory of Nuclear Physics and Technology, Peking University, 100871 Beijing, China}

\definecolor{todored}{RGB}{180,25,35}

\newcommand{\RECO}{\mathrm{R}}
\newcommand{\GEN}{\mathrm{G}}
\newcommand{\zcls}{\mathbf z_{\rm cls}}
\newcommand{\zcont}{\mathbf z_{\rm cont}}

\begin{document}

\title{\papertitle}

\author{Zixun Kou}
\email{zixun.kou@cern.ch}
\affiliation{\paperaffiliation}

\author{Qiang Li}
\email{qliphy0@pku.edu.cn}
\affiliation{\paperaffiliation}

\author{Congqiao Li}
\email{congqiao.li@cern.ch}
\thanks{Corresponding author}
\affiliation{\paperaffiliation}

\date{\today}

\begin{abstract}
Accumulating evidence has established supervised pretraining as a powerful strategy for collider foundation models, yet generator-level information is typically exploited only through discrete class labels. We introduce Sophon++, an extension of the jet foundation model Sophon that combines classification with label-aware contrastive matching between reconstructed jets and their generator-level particle descriptions. We establish a likelihood-ratio connection between contrastive matching and supervised classification, and verify its implications for jet tagging. Pretrained on JetClass-II, Sophon++ retains the original tagging performance while making intra-class physics information more accessible from frozen representations and improving sensitivity in an idealized weakly supervised anomaly search. We further outline a unified pretraining framework for classification and likelihood-based regression, suggesting a broader role for rich generator supervision in collider foundation models.
\end{abstract}

% \keywords{Collider physics, Foundation models, Contrastive learning, Supervised learning, Jet tagging}
\maketitle

% Restrict the contents list to the supplemental sections.
\let\supplementcontentsline\addcontentsline
\renewcommand{\addcontentsline}[3]{}

\section{Introduction}
\label{sec:introduction}

Rapid advances in artificial intelligence have fueled interest in building foundation models for collider physics. The motivation is particularly clear at the Large Hadron Collider (LHC), where the two general-purpose experiments, ATLAS and CMS, use their collision data for thousands of measurements of standard model (SM) processes and searches for new physics. A model pretrained on a broad sample of collisions could therefore learn features that analysts can reuse across different analyses, with the potential to improve physics performance on a wide range of tasks. Recent work has explored this idea at several levels, from detector readout and particle-flow reconstruction~\cite{park2026fm4npp,Mokhtar:2026mlpf} to constituent-level representations of large-radius jets~\cite{Birk:2024knn,Mikuni:2024qsr,Bhimji:2025isp} and entire events represented by reconstructed physics objects~\cite{Ho:2024qyf,Wildridge:2024yeg,Hsu:2026sww}. Across these settings, a central question is: which pretraining strategy would best support a wide range of downstream analyses?

Much of the work on this question has drawn on self-supervised learning (SSL) strategies in computer vision. There, a model can learn from ``unlabeled images'' by matching different views, predicting masked content or its representation, or reproducing the output of a teacher network~\cite{chen2020simple,he2022mae,assran2023ijepa,caron2021dino}. In collider physics, two views can be obtained by transforming a jet or by repeatedly simulating its evolution~\cite{Dillon:2021gag,Zhao:2024jetclr,Harris:2024sra,Rieck:2025resimulation}. Other objectives predict masked particles or their embeddings~\cite{Golling:2024abg,Leigh:2024ked,pjepa,Katel:2024ygn,Bardhan:2025icr}, relate representations at different clustering scales~\cite{Hao:2025abk,Hao:2026rino}, or learn jet features by self-distillation~\cite{Tsoi:2026jbot}. A related line of work trains generative models by next-token prediction~\cite{Birk:2024knn,Hallin:2026omnix} or combines generation and classification in a common model~\cite{Mikuni:2024qsr,Bhimji:2025isp,Hsu:2026sww}.

\emph{Yet discussions of foundation models in collider physics often overlook how strong a starting point collider simulation provides for supervised pretraining.} In vision, obtaining labels generally requires human annotation---early SSL studies trained models with $\mathcal{O}(10^8)$ parameters~\cite{caron2021dino,he2022mae} on ImageNet-1K, which contains only about $10^6$ labeled training images~\cite{deng2009imagenet}. In collider simulation, by contrast, the generator record makes it practical to train models with $10^6$--$10^7$ parameters on samples of $\mathcal{O}(10^8)$ labeled jets. Supervised learning alone on such large-scale datasets has already produced some of the best-performing flavor and boosted-object taggers in ATLAS~\cite{ATLAS:2025dkv,ATL-PHYS-PUB-2026-013} and CMS~\cite{CMS-DP-2025-081,CMS-DP-2026-104}, as well as remarkably powerful event-level classifiers~\cite{Yang:2025jetfree}. Its value also extends to transfer learning or fine-tuning: classification-based pretraining has been shown to achieve the best downstream performance in a study on JetClass when sufficiently large downstream training samples are available~\cite{pjepa}, and studies in recent months have increasingly recognized classification as a competitive pretraining objective~\cite{Elsharkawy:2026objectives,Rankin:2026superjepa,Hsu:2026sww}.
The potential of fine-grained classification targets is particularly illustrated by Sophon, which learns to distinguish 188 categories in JetClass-II, a sample of $1.4\times 10^8$ jets covering two-, three- and four-prong resonance decays and hadronic backgrounds~\cite{Li:2024htp}. The resulting model can be adapted to downstream tasks through either its class scores or its learned jet representation~\cite{CMS:2026yrb,CMS-DP-2026-104,Chen:2026hadron}. This design philosophy is also reflected in the Global Particle Transformer (GloParT) program in CMS, where fine-grained supervision enables state-of-the-art physics sensitivity across a broad range of boosted-jet analyses~\cite{CMS-DP-2026-104,CMS:2026znu,CMS:2026yrb}. Yet even these fine-grained decay categories capture only part of the information available in the generator record, much as an ImageNet label may identify an animal as a cat but does not describe its size and body proportions. This raises a natural question: \emph{Can we exploit richer generator-level information during pretraining to learn representations that go beyond those learned through classification alone?}

We introduce Sophon++ to make richer use of the information available in the generator record. Consider, for example, two jets labeled $X\to b\bar b$ with different angular separations between their $b$ prongs: while a classification-trained encoder may learn this distinction, the classification objective provides no explicit incentive to preserve it. Such intra-class information is particularly valuable for analyses using precomputed jet representations, where model inference needs to be performed only once. To this end, Sophon++ retains the 188-class classification objective of Sophon and introduces an additional CLIP-style contrastive objective~\cite{radford2021clip} based on a label-aware extension of the InfoNCE loss~\cite{oord2018representation}. It aligns reconstructed (RECO) jet constituents with their generator-level (GEN) particle descriptions, incorporating both instance-level and class-level matching. A key contribution of this work is to establish a likelihood-ratio connection between contrastive matching and supervised classification, providing a statistical basis for viewing richer GEN supervision as a natural generalization of classification-based pretraining. Through a series of downstream studies, we demonstrate that Sophon++ makes intra-class physics information more accessible from frozen representations and improves sensitivity in an idealized weakly supervised anomaly search. At the same time, the comparable performance of the two models across several metrics highlights how much can already be achieved through classification-based pretraining on $\mathcal{O}(10^8)$ labeled jets, as illustrated by Sophon.

The main contributions of this work are as follows.
\begin{itemize}
    \item We introduce Sophon++, extending classification-based pretraining with a label-aware contrastive objective that aligns GEN and RECO jet representations, providing a new way to exploit rich generator-level information.
    \item We establish a connection between contrastive matching and classification through ``likelihood ratios'', showing how classification discriminants can be recovered from ``contrastive matching scores'' and verifying this prediction empirically.
    \item We evaluate Sophon++ against Sophon on a range of experimentally motivated downstream tasks, including a weakly supervised anomaly detection benchmark from the original Sophon study, demonstrating the benefits of richer GEN supervision.
    \item We outline a unified pretraining framework for classification and likelihood-based regression, allowing the choice of estimator to be deferred to downstream analyses. This suggests a practical strategy for training future collider foundation models.
\end{itemize}

In short, Sophon++, as an extension of Sophon, demonstrates the potential of large-scale supervised pretraining beyond discrete class labels. We envision that this approach could inform the next generation of broadly applicable supervised models at the LHC, including efforts such as the GloParT program.

\section{Design of Sophon++}
\label{sec:method}
\subsection{Dataset and architecture}

Sophon++ is built on JetClass-II~\cite{jetclass2}, an extension of JetClass~\cite{JetClass} comprising 188 categories of $R=0.8$ anti-$k_{\rm T}$ jets, including two-, three- and four-prong resonance signatures over a broad mass range and 27 hadronic background subcategories induced by quantum chromodynamics (QCD). The simulation uses \textsc{MadGraph5\_aMC@NLO}, \textsc{pythia} and \textsc{delphes}~\cite{Alwall:2014hca,SJOSTRAND2015159,deFavereau:2013fsa}, with a modified CMS card emulating particle-flow reconstruction and tracker impact-parameter resolution~\cite{Li:2024htp}, 50 pileup interactions on average, and PUPPI mitigation~\cite{Bertolini:2014bba}. A key strength of the dataset is that its sample design and training strategy closely follow the CMS GloParT program; moreover, taggers trained on jets reconstructed from its particle-flow candidates achieve performance competitive with that of CMS taggers for both small- and large-radius jets (AK4 and AK8)~\cite{Yang:2025jetfree}, demonstrating that the dataset achieves a high degree of fidelity despite relying on fast simulation. In JetClass-II, resonant jet labels are assigned by matching reconstructed jets to GEN resonances and their decay products, whose four-momenta are also retained in the original dataset.

\begin{figure*}[tbp]
\centering
\includegraphics[width=\textwidth]{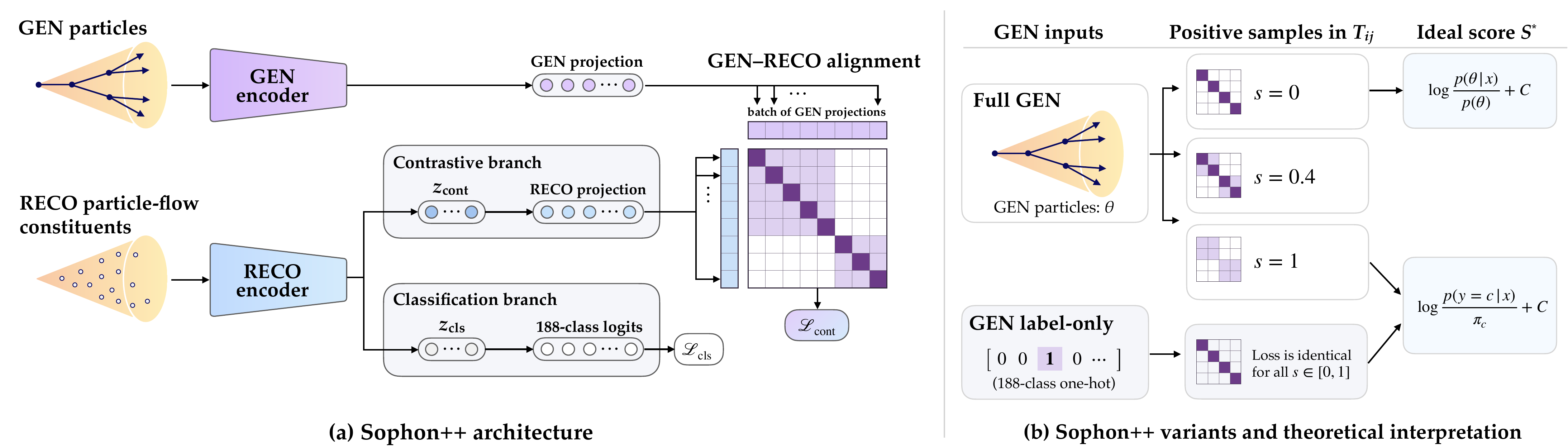}
\caption{Overview of Sophon++ and its theoretical interpretation. (a) Sophon++ employs separate GEN and RECO encoders, with the RECO encoder producing two latent representations for classification and contrastive learning, respectively. The contrastive objective aligns GEN and RECO projections in a label-aware manner. (b) Sophon++ variants with different GEN inputs and positive-pair definitions. With full GEN inputs, the parameter $s$ interpolates between standard pair matching ($s=0$) and uniform within-class matching ($s=1$), with $s=0.4$ used in the nominal Sophon++ model. When the GEN input is reduced to the class label, the contrastive loss becomes independent of $s$. The ideal matching scores in the limiting cases reveal the likelihood-ratio connection between contrastive matching and classification, as derived in Sec.~\ref{sec:theory}.}
\label{fig:architecture}
\end{figure*}

As shown in Fig.~\ref{fig:architecture}~(a), Sophon++ comprises two encoders, one for GEN and one for RECO inputs, both based on the Particle Transformer (ParT) architecture~\cite{pmlr-v162-qu22b}. Unlike ParT and Sophon, which use a single class-attention branch, the RECO encoder of Sophon++ has two branches for classification and contrastive learning, mapping the input jet constituent features to two 128-dimensional latent vectors, $\zcls$ and $\zcont$, respectively. The GEN encoder maps the GEN input to a 64-dimensional latent vector. Separate projection heads then map $\zcont$ and the GEN latent vector to 512-dimensional embeddings $\mathbf z_{\RECO}$ and $\mathbf z_{\GEN}$, respectively, on which the contrastive loss is computed.

\subsection{RECO and GEN inputs}

The RECO encoder of Sophon++ uses the same input features as Sophon~\cite{Li:2024htp}, including constituent kinematics, particle identification, charge, and track impact parameters, retaining up to 128 reconstructed constituents per jet. The GEN encoder takes as input up to 20 generator-level particles. For resonant jets, these include the primary resonance, any intermediate resonances, and their partonic or leptonic decay products. For example, the GEN inputs are $X$, $b$, and $\bar b$ for $X\to b\bar b$, or $X$, $Y_1$, $Y_2$, $c$, $\bar s$, $u$, and $\bar d$ for $X\to Y_1Y_2$ with $Y_1\to c\bar s$ and $Y_2\to u\bar d$. Visible $\tau$ decay products are also included when available. For QCD jets, we use the selected final-generation partons provided by JetClass-II as a pragmatic choice for GEN supervision. Each GEN particle is represented by its kinematics, particle identity, and origin category: primary resonance (e.g., $X$), intermediate resonance (e.g., $Y_1$ or $Y_2$), direct decay product, $\tau$ decay product, or QCD parton. Both encoders use the ParT pairwise interaction features to encode the kinematic relationships between particle pairs, including their invariant mass.

\subsection{Contrastive learning objective}
\label{sec:objective}

Following CLIP~\cite{radford2021clip}, for a batch of $N$ matched pairs, we compute an $N\times N$ matrix of scaled cosine similarity scores,
\begin{equation}
 S_{ij}=\tau\,\hat{\mathbf z}_{\RECO,i}^{\,\top}\hat{\mathbf z}_{\GEN,j},
 \label{eq:similarity}
\end{equation}
where $\hat{\mathbf z}_v=\mathbf z_v/\lVert\mathbf z_v\rVert_2$ for $v\in\{\RECO,\GEN\}$ denotes the corresponding $\ell_2$-normalized RECO or GEN projection defined above, and $\tau$ is the inverse temperature. To account for shared physics information within a class, we generalize the standard InfoNCE loss~\cite{oord2018representation} using the target matrix
\begin{equation}
 \begin{aligned}
 \widetilde T_{ij}&=\begin{cases}
 1,&i=j,\\
 s,&i\ne j,\ y_i=y_j,\\
 0,&y_i\ne y_j,
 \end{cases}\\[2pt]
 T_{ij}&=\frac{\widetilde T_{ij}}{1+s(n_{y_i}-1)},\qquad 0\leq s\leq1,
 \end{aligned}
 \label{eq:target}
\end{equation}
where $y_i$ is the class label and $n_{y_i}$ its multiplicity in the batch. The target sums to unity along both axes, giving the symmetric contrastive loss
\begin{equation}
 \mathcal L_{\rm cont}=-\frac{1}{N}\sum_{i,j}T_{ij}
 \left[\log\frac{e^{S_{ij}}}{\sum_k e^{S_{ik}}}
 +\log\frac{e^{S_{ji}}}{\sum_k e^{S_{ki}}}\right].
 \label{eq:contrastive}
\end{equation}
The parameter $s$ interpolates between standard pair matching ($s=0$, with $T_{ij}=\delta_{ij}$, recovering the InfoNCE loss) and uniform within-class matching ($s=1$, with equal weights for all same-class pairs). For $s=0$, the loss is simply the sum of the cross-entropy losses computed over the rows and columns of the score matrix. Our nominal Sophon++ model uses $s=0.4$, assigning the highest individual target weight to the matched pair while giving partial weights to other same-class pairs. Interestingly, the optimal GEN--RECO matching scores in both limiting cases have clear probabilistic interpretations, summarized in Fig.~\ref{fig:architecture}~(b) and derived in Sec.~\ref{sec:theory}. The full training objective is $\mathcal L=0.5\mathcal L_{\rm cont}+\mathcal L_{\rm cls}$ for the nominal model, where $\mathcal L_{\rm cls}$ is the 188-class cross-entropy loss, the same objective used to train the classification-only baseline, Sophon.

For Sophon++ training, we follow the same reweighting procedure as in Sophon~\cite{Li:2024htp} to equalize the jet $p_{\rm T}$ and mass distributions across the major classes. We train both models for 160 epochs, with 10.24~M jets sampled per epoch. For the Sophon baseline, this doubles the original 80-epoch training schedule, yielding a modest performance gain while matching the training sample budget of Sophon++. Sophon++ is trained on four GPUs with 2048 jets per GPU per step, forming a local $2048\times2048$ contrastive score matrix on each GPU.

\section{Theoretical interpretation}
\label{sec:theory}

Let $x$ denote the RECO input, $\theta$ its GEN description and $\pi_c=p(y=c)$ the class prior in the training sample. We begin by reviewing the probabilistic interpretation of supervised classification. In the ideal cross-entropy limit, the optimal class logit is $h_c^*(x)=\log p(c\mid x)+C(x)$, with $C(x)$ independent of class $c$. The derivation is reviewed in Appendix~\ref{app:classifier}. The classification discriminant for distinguishing class $a$ from class $b$ is then
\begin{equation}
 D_{a,b}^{\rm cls}(x)=\frac{e^{h_a^*(x)}}{e^{h_a^*(x)}+e^{h_b^*(x)}}
 =\frac{p(a\mid x)}{p(a\mid x)+p(b\mid x)},
 \label{eq:classifierdisc}
\end{equation}
which ranks jets by $p(x\mid a)/p(x\mid b)$, as follows from the Neyman--Pearson lemma and Bayes' rule~\cite{Cranmer:2015bka}. This recovers the well-known result that a classifier trained with cross-entropy provides an estimator of the likelihood ratio between two classes.

The standard pair-matching objective used in CLIP ($s=0$ in Eq.~\eqref{eq:target}) has an analogous probabilistic interpretation. Here, the two hypotheses are that $x$ and $\theta$ originate from the same simulated jet or that they are drawn independently from their respective marginal distributions in the training sample. The ideal matching score is then
\begin{equation}
 S_0^*(x,\theta)=\log\frac{p(x,\theta)}{p(x)p(\theta)}+C
 =\log\frac{p(\theta\mid x)}{p(\theta)}+C,
 \label{eq:contrastiveoptimum}
\end{equation}
where $C$ is a common offset. This result holds for any batch size $N\geq 2$, as derived in Appendix~\ref{app:matching}. The distinction between classification and contrastive pretraining can thus be understood in terms of the hypotheses being compared: while the classifier estimates a likelihood ratio between two classes, the contrastive model estimates a likelihood ratio between matched and independently drawn GEN--RECO pairs.

An interesting connection emerges when the GEN description is reduced to the class label, i.e., $\theta=y$. Equation~\eqref{eq:contrastiveoptimum} then reduces to
\begin{equation}
 S_{\rm label}^*(x,c)=\log\frac{p(c\mid x)}{\pi_c}+C.
 \label{eq:labelscore}
\end{equation}
Consequently, reweighting the exponentiated contrastive scores $q_c(x)=e^{S^*_{\rm label}(x,c)}$ by the corresponding training class fractions $\pi_c$ recovers the classification discriminant,
\begin{equation}
 D_{a,b}^{\rm cont}(x)=\frac{\pi_a q_a(x)}{\pi_a q_a(x)+\pi_b q_b(x)}
 =D_{a,b}^{\rm cls}(x).
 \label{eq:recover}
\end{equation}
This establishes a direct connection between label-only contrastive pretraining and classification-based pretraining. Furthermore, the label-only contrastive loss is independent of $s$, since all GEN embeddings within a given class are identical.

We now return to the full GEN description $\theta$ and consider the other limiting case, $s=1$. The large-batch limit $N\to\infty$ corresponds to drawing $x$ and $\theta$ independently within a common class. Specifically, if the class label is determined by the GEN input, i.e., $y=y(\theta)$, the optimal score in this limit takes the simple form
\begin{equation}
    S_{\text{within-class}}^*(x,\theta) = \log\frac{p(y(\theta)\mid x)}{\pi_{y(\theta)}}+C,
    \label{eq:classblockoptimum}
\end{equation}
which recovers the same functional form as Eq.~\eqref{eq:labelscore} (we provide a detailed derivation in Appendix~\ref{app:classblock}). Figure~\ref{fig:architecture}~(b) summarizes the theoretical connections of these models. These connections motivate the Sophon++ variants investigated in the following experiments.

\section{Experiments}
\label{sec:experiments}

\subsection{Recovering tagging performance from contrastive representations}
\label{sec:clsexp}

As a first step toward establishing contrastive pretraining as an extension of classification-based pretraining, we design two experiments to test whether conventional jet-tagging performance can be recovered from contrastive representations. First, to examine whether the contrastive representation of the nominal Sophon++ retains the information needed for the original classification task, we freeze the contrastive jet vector and train a new classification head to predict the 188 classes of JetClass-II. Table~\ref{tab:classification} reports the performance on the JetClass-II validation set. As expected, the classification branch of the nominal Sophon++ model achieves nearly the same accuracy and cross-entropy loss as Sophon. The new classification head trained on the frozen contrastive representation achieves comparable performance, indicating that the representation retains the information needed to recover the original classification performance.

\begin{table}[t]
\centering
\caption{Performance of Sophon and Sophon++ on the JetClass-II validation set. The first two rows report the performance of the original pretraining heads, while the last row corresponds to a new 188-class classification head trained on the frozen Sophon++ contrastive representation. The comparable performance across all three cases demonstrates that the contrastive representation retains the information needed to recover the original classification performance.}
\label{tab:classification}
\small
\resizebox{\columnwidth}{!}{%
\begin{tabular}{lccc}
\toprule
Model & Accuracy & Cls.\ loss & Cont.\ loss \\
\midrule
Sophon & $0.5241$ & $1.619$ & -- \\
Sophon++ & $0.5249$ & $1.618$ & $9.19$ \\
Sophon++ cont.\ (new cls.\ head) & $0.5246$ & $1.622$ & -- \\
\bottomrule
\end{tabular}%
}
\end{table}

\begin{figure}[!tbp]
\centering
\includegraphics[width=\linewidth]{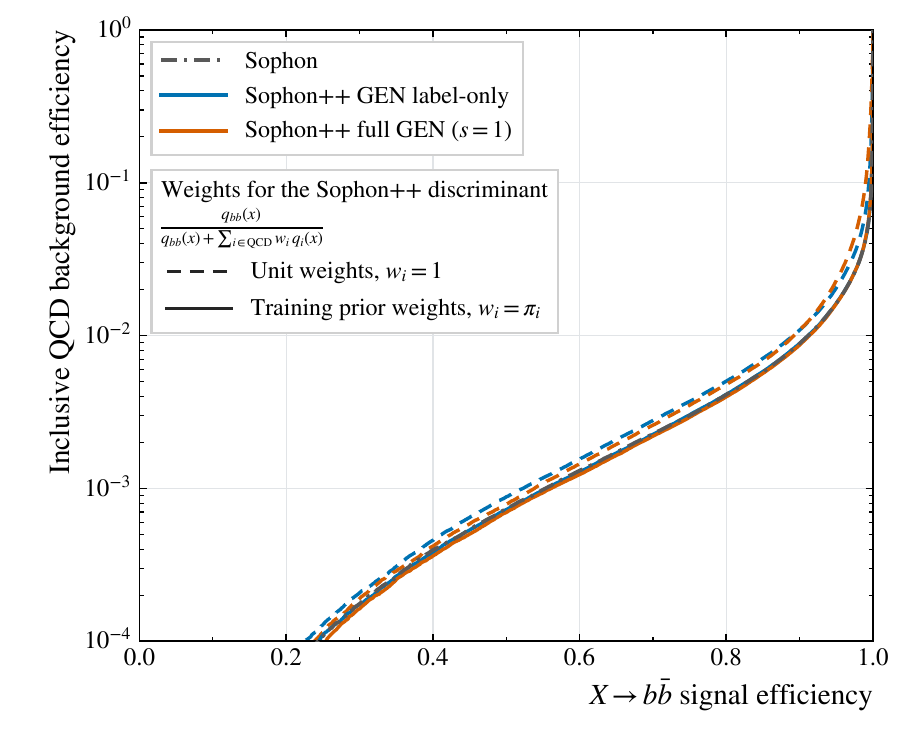}
\caption{Comparison of $X\to b\bar b$ versus QCD tagging performance using discriminants constructed from the Sophon classification head and the contrastive matching scores of the GEN label-only and full GEN ($s=1$) variants of Sophon++. For both variants, the results confirm the theoretical prediction that reweighting the exponentiated matching scores by the training class fractions recovers the classification discriminant.}
\label{fig:recovery}
\end{figure}

A more direct test of the theoretical prediction in Sec.~\ref{sec:theory} is to recover tagging discriminants from the contrastive matching scores themselves, without training an additional classification head. We compare the $X\to b\bar b$ versus QCD discriminants constructed from class probabilities $s_c(x)$ from Sophon and contrastive scores $q_c(x)=e^{S(x,c)}$ from Sophon++:
\begin{equation}
 \begin{aligned}
 D^{\rm cls}_{bb,{\rm QCD}}&=\frac{s_{bb}}{s_{bb}+\sum_{c\in{\rm QCD}}s_c},\\
 D^{\rm cont}_{bb,{\rm QCD}}&=\frac{w_{bb}q_{bb}}{w_{bb}q_{bb}+\sum_{c\in{\rm QCD}}w_cq_c}.
 \end{aligned}
 \label{eq:composite}
\end{equation}
For the GEN label-only variant of Sophon++, $S(x,c)$ is computed against the fixed GEN embedding of each class $c$; for the full GEN $s=1$ model, since GEN embeddings need not be identical within a class, the class embedding is the normalized mean of the GEN embeddings in that class. Equation~\eqref{eq:recover} predicts that the discriminant constructed from the contrastive scores recovers the ideal classification discriminant when $w_c=\pi_c$. Figure~\ref{fig:recovery} confirms this prediction: with $w_c=\pi_c$, both Sophon++ variants achieve $X\to b\bar b$ versus QCD tagging performance in excellent agreement with Sophon, whereas uniform weights ($w_c=1$) yield slightly worse performance. We observe the same behavior for $X\to c\bar c$ and $X\to q\bar q$ tagging against QCD jets. Remarkably, these results confirm the theoretical prediction that classification discriminants can be recovered from contrastive matching scores by reweighting with the training class fractions.

\subsection{Downstream jet tagging}
\label{sec:frozentasks}

We next examine the information accessible from the frozen Sophon and Sophon++ representations across a range of downstream classification tasks. While many studies of pretrained jet models focus on established benchmarks such as top tagging~\cite{Mikuni:2024qsr,Golling:2024abg,Katel:2024ygn,Bardhan:2025icr,Hao:2025abk,Elsharkawy:2026objectives}, we design dedicated downstream tasks. We consider it important to maintain the same simulation and reconstruction setup as in pretraining (JetClass-II). This allows us to isolate the transfer of learned physics information from differences in detector simulation or jet reconstruction, reflecting a realistic use case of foundation models within a collider experiment where a common jet representation is shared across analyses. Moreover, rather than revisiting common tagging tasks that may already be covered in pretraining (e.g., top tagging), we focus on more specialized tagging tasks motivated by individual physics analyses.

For each task, we train readouts on the frozen classification representation of Sophon, and on the classification, contrastive, or concatenated representations of Sophon++ (denoted Sophon++ cls., Sophon++ cont., and Sophon++ cls.$+$cont., respectively). Each single-branch vector has 128 dimensions, while the Sophon++ cls.$+$cont. case has 256 dimensions. The readout widths are $N_{\rm input}\to256\to512\to256\to N_{\rm output}$ to provide sufficient capacity for the downstream tasks.

\paragraph*{Angular substructure.}
The first task provides a simple illustration of the accessibility of intra-class information. We divide JetClass-II $X\to b\bar b$ jets into ten bins of the GEN separation $\Delta R_{bb}$, namely $[0,0.1)$, $[0.1,0.2)$, $\cdots$, $[0.8,0.9)$, and $[0.9,\infty)$. The mean accuracy over five runs increases from $67.27\%$ for Sophon to $76.59\%$ for Sophon++ cont. This directly demonstrates that supervision with the full GEN-level $X\to b\bar b$ kinematics makes intra-class decay information more accessible from the Sophon++ representation.

\paragraph*{$WW^{(*)}$ configurations.}
In this task, we generate four hadronic $X\to WW^{(*)}$ signal samples at fixed nominal $m_W/m_X\in\{0.2,0.4,0.6432,0.8\}$, in contrast to the JetClass-II $X\to Y^{(*)}Y^{(*)}$ samples, where $m_Y/m_X$ is sampled uniformly over $[0.2,0.8]$~\cite{jetclass2}.  The fixed mass ratios in this downstream task test whether the representations can distinguish decay configurations of the kind targeted by a specific analysis. For example, a search for boosted SM $H\to WW^*$ targets a topology with a nominal mass ratio $m_W/m_H\simeq0.6432$, as in the CMS search for high-$p_{\rm T}$ Higgs bosons~\cite{CMS:2026yrb}. We therefore label the corresponding configuration ``SM'' and the other three ``0.2'', ``0.4'', and ``0.8'', respectively.
This five-class training sample includes 5.7~M signal and 2.9~M QCD jets, giving a total of 8.6~M jets. The validation and test samples each contain 25\% as many jets as the training sample. We report accuracy among the four signal classes and QCD rejection at 50\% signal efficiency for each signal class $c$, using downstream class probabilities $s_c$ and $s_{\rm QCD}$:
\begin{equation}
 D_{c,{\rm QCD}}=\frac{s_c}{s_c+s_{\rm QCD}},\quad
 \mathrm{Rej}_{50}(c,{\rm QCD})=\left.\frac{1}{\epsilon_{\rm QCD}}\right|_{\epsilon_c=0.5}.
 \label{eq:rejection}
\end{equation}

The results are shown in the first group of Table~\ref{tab:downstream}. First, Sophon++ cls. achieves broadly comparable performance to Sophon, providing a baseline for the classification-based representations. A modest improvement is seen in signal accuracy from $54.93\%$ (Sophon) to $55.47\%$ (Sophon++ cont.), reaching $55.89\%$ with the combined representation (Sophon++ cls.$+$cont.), which also yields the highest central QCD rejections among the main frozen representations.

\paragraph*{Hadronic $W$ charge.}
JetClass-II labels do not explicitly distinguish resonance charges, although RECO constituent charges are available. Motivated by several established charge-asymmetry studies~\cite{Chen:2020wcharge,CMS-DP-2024-044}, we design a task to distinguish hadronic $W^+$, $W^-$ and QCD jets using 9.4~M dedicated SM $W$ jets and 4.8~M QCD jets. As in the previous task, we report the classification accuracy among the signal classes and the QCD rejection at 50\% signal efficiency for each signal class. As shown in Table~\ref{tab:downstream}, Sophon++ cont. improves QCD rejection but yields lower charge classification accuracy than Sophon. Combining the two Sophon++ representations improves both metrics, reaching a charge accuracy of $77.11\%$ and giving the highest QCD rejection for both charges among the frozen representations considered. Together with the $WW^{(*)}$ results, this suggests that the classification and contrastive representations retain complementary information; although Sophon already provides a strong baseline, combining the classification and contrastive representations can further improve downstream performance.

\subsection{Full fine-tuning and Sophon++ variants}
\label{sec:ablations}

We also perform full fine-tuning experiments with Sophon and Sophon++. We attach a new linear head ($128\to N_{\rm output}$) and fine-tune the RECO encoder together with the selected aggregation branch (classification for Sophon and contrastive for Sophon++). In the second group of Table~\ref{tab:downstream}, results show broadly comparable performance after fine-tuning: Sophon has slightly higher $WW^{(*)}$ signal accuracy, Sophon++ higher central QCD rejections, and both have nearly identical charge accuracy. This is consistent with the observation in Ref.~\cite{pjepa} that large-scale classification-based pretraining already provides a strong starting point for downstream classification, particularly when substantial downstream supervision is available.

We further investigate the Sophon++ variants illustrated in Fig.~\ref{fig:architecture}~(b), using their frozen contrastive representations in the same downstream tasks. The third group of Table~\ref{tab:downstream} shows that standard pair matching ($s=0$) with full GEN inputs underperforms the other variants on both tasks. This highlights the importance of incorporating \emph{class-level} information into the contrastive objective for the downstream classification tasks considered here. We attribute this observation to the fact that, although the ideal scores encode $p(\theta\mid x)/p(\theta)$, extracting class probabilities requires marginalization, $p(c\mid x)=\int_{y(\theta)=c}p(\theta\mid x)\,\mathrm d\theta$. Explicit class-aware targets may thus facilitate this extraction. In addition, the nominal $s=0.4$ model improves $WW^{(*)}$ accuracy and QCD rejection in both tasks relative to $s=1$ (although the latter achieves slightly higher charge accuracy). These results suggest that an intermediate value of $s$, incorporating both class-level and intra-class GEN supervision, offers a more effective balance for the downstream tasks considered here.

\begin{table*}[!t]
\centering
\caption{Downstream test performance of transfer learning and full fine-tuning for $X\to WW^{(*)}$ and hadronic $W$-charge classification. The accuracies are computed among the four $X\to WW^{(*)}$ signal classes and between hadronic $W^+$ and $W^-$, respectively. For each signal class, $\mathrm{Rej}_{50}$ is the QCD rejection at 50\% signal efficiency. Entries are the mean $\pm$ sample standard deviation over five seeds.
(1) The main experiments use frozen latent vectors for transfer learning. The classification branch of Sophon++ (cls.) serves as a reference for Sophon. Boldface indicates the highest central value in the frozen-representation group for each metric.
(2) Full fine-tuning updates the corresponding RECO encoder and selected branch together with a new classification head.
(3) The Sophon++ training variants and their interpretation are illustrated in Fig.~\ref{fig:architecture}~(b).}
\label{tab:downstream}
\small
\setlength{\tabcolsep}{3pt}
\resizebox{\textwidth}{!}{%
\begin{tabular}{@{}lcccccccc@{}}
\toprule
 & \multicolumn{5}{c}{$X\to WW^{(*)}$} & \multicolumn{3}{c}{Hadronic $W$ charge} \\
\cmidrule(lr){2-6}\cmidrule(l){7-9}
 & Accuracy & \multicolumn{4}{c}{$\mathrm{Rej}_{50}$ against QCD} & Accuracy & \multicolumn{2}{c}{$\mathrm{Rej}_{50}$ against QCD} \\
\cmidrule(lr){3-6}\cmidrule(l){8-9}
Model & [\%] & 0.2 & 0.4 & SM & 0.8 & [\%] & $W^+$ & $W^-$ \\
\midrule
\multicolumn{9}{l}{\emph{\textbf{Frozen representations (main experiment)}}} \\
Sophon & $54.93 \pm 0.03$ & $1491 \pm 15$ & $172.6 \pm 1.9$ & $99.24 \pm 0.48$ & $61.31 \pm 0.40$ & $75.66 \pm 0.03$ & $534.7 \pm 7.3$ & $648.2 \pm 9.7$ \\
Sophon++ cls. & $54.74 \pm 0.04$ & $1627 \pm 32$ & $173.8 \pm 1.3$ & $100.96 \pm 0.49$ & $61.12 \pm 0.28$ & $74.91 \pm 0.04$ & $544.6 \pm 4.8$ & $650.3 \pm 6.7$ \\
Sophon++ cont. & $55.47 \pm 0.04$ & $1640 \pm 19$ & $174.5 \pm 2.1$ & $100.71 \pm 0.54$ & $61.86 \pm 0.19$ & $74.24 \pm 0.04$ & $583.1 \pm 4.9$ & $699.6 \pm 9.4$ \\
Sophon++ cls.$+$cont. & $\mathbf{55.89 \pm 0.02}$ & $\mathbf{1740 \pm 20}$ & $\mathbf{174.9 \pm 0.4}$ & $\mathbf{101.22 \pm 0.68}$ & $\mathbf{62.24 \pm 0.31}$ & $\mathbf{77.11 \pm 0.02}$ & $\mathbf{628.4 \pm 4.4}$ & $\mathbf{751.8 \pm 10.1}$ \\
\midrule
\multicolumn{9}{l}{\emph{Full fine-tuning experiments}} \\
Sophon & $60.83 \pm 0.08$ & $2141 \pm 67$ & $191.6 \pm 8.5$ & $100.3 \pm 3.6$ & $64.4 \pm 1.6$ & $86.89 \pm 0.02$ & $966.2 \pm 5.6$ & $1194 \pm 19$ \\
Sophon++ cont. & $60.54 \pm 0.06$ & $2395 \pm 65$ & $196.4 \pm 12.0$ & $103.0 \pm 5.0$ & $66.4 \pm 3.0$ & $86.91 \pm 0.01$ & $989.6 \pm 9.7$ & $1232 \pm 22$ \\
\midrule
\multicolumn{9}{l}{\emph{Sophon++ model variants}} \\
Sophon++ full GEN, $s=0$ & $52.45 \pm 0.03$ & $850 \pm 20$ & $131.5 \pm 1.4$ & $76.79 \pm 0.39$ & $46.45 \pm 0.24$ & $61.96 \pm 0.02$ & $470.2 \pm 4.6$ & $564.3 \pm 7.1$ \\
Sophon++ full GEN, $s=1$ & $55.15 \pm 0.05$ & $1631 \pm 25$ & $172.2 \pm 2.7$ & $99.12 \pm 0.94$ & $60.70 \pm 0.61$ & $74.59 \pm 0.03$ & $551.0 \pm 3.5$ & $672.2 \pm 10.4$ \\
Sophon++ GEN label-only & $54.31 \pm 0.03$ & $1421 \pm 15$ & $167.6 \pm 2.1$ & $97.82 \pm 0.62$ & $60.77 \pm 0.33$ & $77.01 \pm 0.02$ & $482.4 \pm 8.2$ & $594.6 \pm 6.1$ \\
\bottomrule
\end{tabular}%
}
\end{table*}

\subsection{Training sample size and dijet anomaly detection}
\label{sec:anomaly}

\begin{figure}[!tbp]
\centering
\makebox[\linewidth][l]{\hspace*{1.5mm}%
  \includegraphics[width=\linewidth]{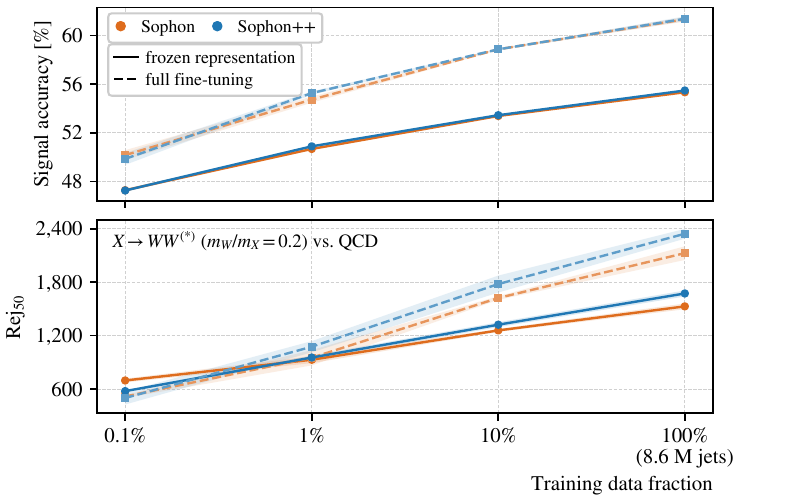}}\par\smallskip
\includegraphics[width=\linewidth]{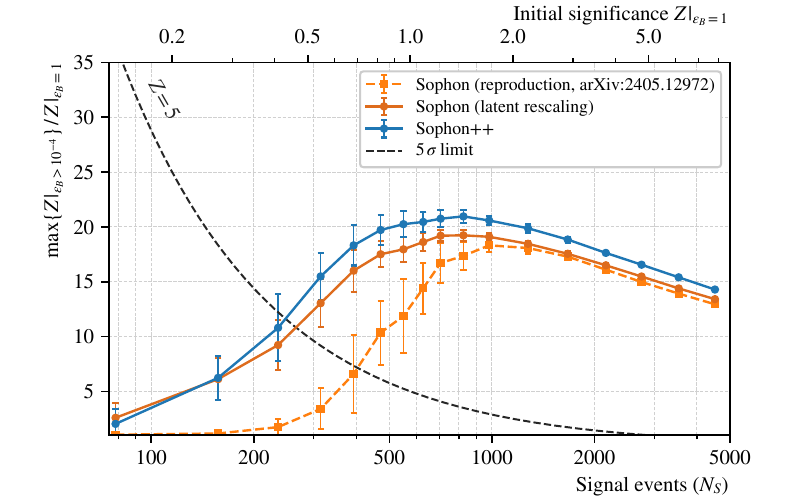}
\caption{Upper panels: four-class signal accuracy and QCD rejection at 50\% signal efficiency for the $m_W/m_X=0.2$ signal in the $X\to WW^{(*)}$ task. Frozen representations and full fine-tuning are compared as the training sample increases from 0.1\% to 100\% of 8.6~M jets. Lower panel: maximum significance improvement $Z_{\max}/Z_0$ in the idealized dijet anomaly search as a function of the expected signal yield in the signal region. The curves compare Sophon with and without latent rescaling and Sophon++. The upper axis gives the significance before selection, and the $5\sigma$ line marks the improvement required for discovery.}
\label{fig:anomaly}
\end{figure}

We further investigate the performance of frozen representations and full fine-tuning on the $X\to WW^{(*)}$ classification task introduced in Sec.~\ref{sec:frozentasks}, varying the training sample size over three orders of magnitude. Performance with limited downstream supervision is particularly relevant to weakly supervised anomaly detection, where the signal admixture can be very small. Given the demonstrated benefits of pretrained jet representations in such searches~\cite{Li:2024htp}, we examine whether Sophon++ can further improve their sensitivity. The dijet anomaly detection experiment in Ref.~\cite{Li:2024htp} aims to search for the BSM triboson process $W'\to W\phi\to WWW\to 6q$ with $m_{W'}=3$~TeV and $m_\phi=400$~GeV. Here, signal and SM background events are simulated using the same detector setup as JetClass-II. Events passing the boosted-jet trigger must contain at least two large-radius jets with $p_{\rm T}>250$~GeV and $|\eta|<2.5$. The signal region (SR), defined by $2500<m_{JJ}<3100$~GeV, contains approximately 330~k SM events for an integrated luminosity of 40~fb$^{-1}$. We adopt the idealized anomaly detection (IAD) scenario, training a classifier to distinguish pure SM background from SM events admixed with varying numbers of signal events. Assuming perfect knowledge of the background distribution in the SR, this setup benchmarks the sensitivity achievable with a given choice of input features.

For the $X\to WW^{(*)}$ experiments with varying training sample sizes, we adopt the readout architectures described previously, adjusting the number of epochs and the initial learning rate for each sample size. Notably, the average norm of the Sophon latent vectors on this dataset is nearly a factor of 16 smaller than that of the Sophon++ contrastive representation $\zcont$. This difference in feature magnitude can substantially affect optimization in the small-sample regime, where training involves relatively few optimization steps. We therefore rescale the Sophon features to a magnitude comparable to that of $\zcont$, facilitating readout optimization in both the small-sample $X\to WW^{(*)}$ experiments and the anomaly detection experiment. As shown in the upper panels of Fig.~\ref{fig:anomaly}, full fine-tuning consistently improves the signal classification accuracy over the use of frozen representations, whereas frozen representations achieve better QCD rejection in the limited-data regime. Sophon++ provides modest improvements in QCD rejection at several training sample sizes, although Sophon performs better at the smallest sample size.

For the anomaly detection experiment, we train weakly supervised classifiers on the frozen 128-dimensional jet representations of Sophon and Sophon++, adopting the network architecture and training setup of Ref.~\cite{Li:2024htp}, with only a short training schedule. We quantify the sensitivity in terms of the maximum significance improvement,
\begin{equation}
    \frac{Z_{\rm max}}{Z_0}=\frac{\max_{\epsilon_B>10^{-4}}Z(\epsilon_B)}{Z(\epsilon_B=1)},
    \label{eq:significance_improvement}
\end{equation}
where $Z$ is the Asimov discovery significance and $\epsilon_B$ is the background efficiency. The lower panel of Fig.~\ref{fig:anomaly} compares the anomaly detection sensitivity achieved with Sophon and Sophon++, together with the original Sophon results reported in Ref.~\cite{Li:2024htp}. Interestingly, rescaling the Sophon latent vectors alone leads to a substantial improvement in sensitivity, particularly at low signal yields, revealing that the potential of the original Sophon representation was not fully exploited in Ref.~\cite{Li:2024htp}. Sophon++ further improves the sensitivity over this strengthened baseline once the signal admixture is sufficiently large for the weakly supervised classifier to learn discriminating signal features. In particular, Sophon++ reduces the expected signal yield required for a $5\sigma$ discovery from 265 to 245 events, compared with 400 events for the original baseline. These results demonstrate the potential of the richer generator-level supervision in Sophon++ to produce representations that are better suited to weakly supervised anomaly detection.

\section{Extended discussion}
\label{sec:discussion}

The studies presented above exploit the generator record of each jet, including the four-momenta and identities of the resonances and their decay products. The probabilistic interpretation in Sec.~\ref{sec:theory}, however, suggests \emph{a broader use of CLIP-style pretraining}, in which the GEN description can instead be a set of physics quantities relevant to the intended downstream tasks. We illustrate this possibility by establishing a connection to regression and discussing how classification and regression could be unified within the same pretraining framework.

A common task in collider physics is to estimate an unobserved quantity $z$ from measured observables $x$, e.g., to infer the mass of a heavy resonance from the reconstructed constituents of a boosted jet~\cite{CMS-DP-2026-104}. In the ideal limit, a neural network trained with the mean squared error (MSE) learns the conditional mean $\mathbb{E}[z\mid x]$. This point estimate does not capture the full shape of $p(z\mid x)$ and may even lie in a region of low probability for multimodal distributions. Meanwhile, histogram-based approaches to regression (e.g., Ref.~\cite{Yang:2025jetfree}) retain more information by estimating $p(z\mid x)$ in discrete bins of $z$. Both approaches, however, depend on the training prior $p(z)$ through Bayes' rule.

The same statistical problem of estimating $z$ from $x$ also arises in ``simulation-based detector calibration'' in the context of collider physics, where several studies have explored the maximum likelihood estimator (MLE), $\hat z_{\rm ML}(x)=\arg\max_z p(x\mid z)$, which is independent of the prior on $z$. In practice, this property requires that the conditional density $p(x\mid z)$ remains unchanged under variations of the prior and be accurately learned over the relevant range of $z$. Examples of neural-network-based approaches include parameterizing the log-likelihood ratio with a Gaussian ansatz~\cite{Gambhir:2022frequentist,Gambhir:2022priors} and modeling the likelihood with conditional normalizing flows~\cite{Du:2024flows}.

Interestingly, CLIP-style pretraining provides a natural route to obtaining the MLE. Consider the standard pair-matching objective ($s=0$), with the GEN description reduced to the scalar quantity $\theta=z$. From Eq.~\eqref{eq:contrastiveoptimum}, the optimal exponentiated matching score satisfies
\begin{equation}
    e^{S_0^*(x,z)}\propto
    \frac{p(z\mid x)}{p(z)}
    =\frac{p(x\mid z)}{p(x)}.
    \label{eq:discussion_ratio}
\end{equation}
Since $p(x)$ is independent of $z$ for a fixed observation $x$, maximizing the optimal matching score over $z$ recovers the MLE. This is closely related to neural ratio estimation in simulation-based inference~\cite{Durkan:2020contrastive,Miller:2022cnre}. A practical advantage of the two-encoder architecture is that the GEN projections for a grid of hypotheses $\{z_i\}$ can be precomputed. The relative likelihood as a function of $z$ can then be evaluated through scaled dot products with the RECO projection. For example, $e^{S(x,z_i)}/\sum_j e^{S(x,z_j)}$ estimates the relative likelihood normalized over the grid, and its maximum gives a discretized estimate of the MLE.

A particularly relevant extension is ``class-aware regression'', widely used in collider physics, as exemplified by the class-aware mass regression in CMS GloParT~\cite{CMS-DP-2026-104} and flavor-aware energy regression for small-radius jets~\cite{CMS-DP-2025-081}. In the contrastive framework, the GEN encoder can take both the class label and the regression target as input, $\theta=(c,z)$. The optimal score then satisfies $e^{S_0^*(x,(c,z))}\propto p(x\mid z,y=c)/p(x)$. By fixing $c$ and varying $z$ in the GEN input, one can recover the class-specific relative likelihood and the corresponding MLE, $\hat z_{{\rm ML},c}(x)=\arg\max_z S_0^*(x,(c,z))$, from the same RECO projection without dedicated regression heads.

This points to a more general picture in which the GEN description $\theta$ can comprise both discrete and continuous physics quantities. By learning the common density ratio $p(\theta\mid x)/p(\theta)$, a single RECO representation could support classification, regression, and likelihood reconstruction for continuous quantities such as mass and $p_{\rm T}$. The relevant likelihood information can be accessed simply by querying the RECO representation with different GEN embeddings. This suggests a unified supervised pretraining strategy in which the GEN description specifies the physics information to be retained, while the choice of estimator is deferred to downstream analyses. We leave the development of this approach to future work, with a view toward the next generation of broadly applicable supervised models at the LHC.

\section{Conclusion}

In this work, we have revisited supervised pretraining for collider foundation models by exploiting generator-level information beyond discrete class labels. Sophon++ combines classification with label-aware GEN--RECO contrastive matching. A key contribution is to establish the likelihood-ratio connection between contrastive matching and classification, with striking agreement in the jet-tagging experiments. In addition, a central finding of this work is that richer GEN supervision makes intra-class physics information more accessible from frozen jet representations, while retaining the strong tagging performance of classification-based pretraining. Sophon++ further improves sensitivity in an idealized weakly supervised dijet anomaly search. Beyond Sophon++, the likelihood-ratio interpretation suggests a unified framework for classification and likelihood-based regression, in which the physics information targeted during pretraining can be specified independently of the downstream estimator. Taken together, these findings highlight the largely unstudied potential of generator-level information in collider foundation model pretraining.

\begin{acknowledgments}
This work is supported by the National Natural Science Foundation of China (NSFC) under Grants No.~12325504 and No.~12605173. We thank our colleagues Loukas Gouskos, Ahmed Hammad, Philip Harris, Ke Li, and Huilin Qu for helpful discussions on various occasions, including the Higgs/Charm Workshop 2024 and the AI+HEP in East Asia Workshop 2025. This research is supported in part by the computing resources provided by the Institute of High Energy Physics, Chinese Academy of Sciences.
\end{acknowledgments}

\section*{Author contributions and disclosure of AI use}
This work originated in 2024 with CL's proposal of the CLIP-style pretraining strategy in Fig.~\ref{fig:architecture}~(a). ZK performed the model training and experiments under the supervision of QL and CL. ZK and CL analyzed the results and wrote the manuscript. A turning point came in mid-2026, when ZK proposed investigating class-aware contrastive objectives, a key step towards improving upon Sophon. This development motivated us to investigate the theoretical properties of the contrastive objectives ($s=0$, $s=1$, and intermediate values). During this investigation, discussions with OpenAI's GPT-5.6 Sol introduced us to the statistical interpretation of CLIP rooted in the InfoNCE loss~\cite{oord2018representation}. This insight inspired us to draw connections with existing statistical studies in collider physics~\cite{Gambhir:2022frequentist,Gambhir:2022priors}, leading to the theoretical developments in Secs.~\ref{sec:theory} and~\ref{sec:discussion}. The authors wrote the main text with language polishing by OpenAI's GPT-6.3 Astra. The theoretical derivations in Appendix~\ref{app:theory} were initially drafted by GPT-6.3 and subsequently refined under the authors' guidance for clarity and readability. The authors take full responsibility for the scientific content.

% References
\bibliography{main}

% Supplementary Material
\clearpage
\input{supp}

\end{document}

%% file: supp.tex
\onecolumngrid
\let\addcontentsline\supplementcontentsline
\appendix
\counterwithout*{equation}{section}
\setcounter{equation}{0}
\setcounter{figure}{0}
\setcounter{table}{0}
\setcounter{page}{1}
\renewcommand{\theequation}{S\arabic{equation}}
\renewcommand{\thefigure}{S\arabic{figure}}
\renewcommand{\thetable}{S\Roman{table}}
\renewcommand{\thepage}{S\arabic{page}}
\renewcommand{\theHequation}{supp.\arabic{equation}}
\renewcommand{\theHfigure}{supp.\arabic{figure}}
\renewcommand{\theHtable}{supp.\arabic{table}}

\begin{center}
  {\large\bfseries Supplemental Material for\par
  \papertitle\par}
  \medskip
  {\spaceskip=5pt\relax
    Zixun Kou, Qiang Li, and Congqiao Li\par
  }
  {\small\itshape \paperaffiliation}\par
  {\small (Dated: \today)}
\end{center}

\tableofcontents

\section{Derivation of the optimal classification and contrastive scores}
\label{app:theory}

In this appendix, we derive the optimal classification and contrastive matching scores presented in Sec.~\ref{sec:theory}. Throughout, we consider the ideal limit in which the model has sufficient capacity and training reaches the minimum of the expected loss over the training distribution. Accordingly, we treat the classification logits and contrastive matching scores as unrestricted functions of their inputs.

\subsection{Optimal logits for supervised classification}
\label{app:classifier}

We begin by revisiting and deriving the well-known result that a classifier trained with the cross-entropy loss learns the conditional class probabilities---this result serves as the basis for our subsequent derivations of the optimal contrastive matching scores. Consider a classifier that assigns an input $x$ to one of $K$ classes. Let $h_c(x)$ denote the logit for class $c$, and let $q(c\mid x)$ denote the corresponding predicted probability obtained from the softmax function,
\begin{equation}
    q(c\mid x)=\frac{e^{h_c(x)}}{\sum_{k=1}^{K}e^{h_k(x)}}.
\end{equation}
The expected cross-entropy loss over the training distribution is given by
\begin{equation}
    \mathcal{L}_{\rm cls}
    =-\mathbb{E}_{p(x,y)}\left[\log q(y\mid x)\right].
\end{equation}
By first taking the expectation over the class label at a fixed value of $x$, the loss can be written as
\begin{equation}
    \mathcal{L}_{\rm cls}
    =-\mathbb{E}_{p(x)}
    \left[\sum_{c=1}^{K}p(c\mid x)\log q(c\mid x)\right].
\end{equation}
Thus, for a given input $x$, the classifier is trained to minimize the cross-entropy between the true conditional class probabilities $p(c\mid x)$ and the predicted probabilities $q(c\mid x)$.

To see why the minimum is attained when these two distributions agree, we rewrite the loss as
\begin{equation}
    \mathcal{L}_{\rm cls} = -\mathbb{E}_{p(x)} \left[\sum_{c=1}^{K}p(c\mid x)\log p(c\mid x)\right] +\mathbb{E}_{p(x)} \left[\sum_{c=1}^{K}p(c\mid x) \log\frac{p(c\mid x)}{q(c\mid x)}\right].
\end{equation}
The first term is independent of the classifier, while the second term is the expectation of the Kullback--Leibler (KL) divergence between the true and predicted conditional distributions. The KL divergence is non-negative and vanishes if and only if the two distributions agree. Consequently, the expected cross-entropy is minimized when
\begin{equation}
    q^*(c\mid x)=p(c\mid x).
\end{equation}
Substituting the definition of the softmax function and taking the logarithm, we obtain
\begin{equation}
    h_c^*(x)=\log p(c\mid x)+C(x),
\end{equation}
where $C(x)$ is an arbitrary function of $x$ that is common to all classes. This freedom arises because adding the same offset to all logits does not change the softmax probabilities. We thus recover the first result in Sec.~\ref{sec:theory}.

\subsection{Optimal matching scores for the standard contrastive objective}
\label{app:matching}

We now consider the standard symmetric pair-matching objective in Eq.~\eqref{eq:contrastive}, with $T_{ij}=\delta_{ij}$ (i.e., the $s=0$ case). We first focus on the RECO-to-GEN matching direction, corresponding to the row-wise cross-entropy of the score matrix. For a given RECO input $x$, the task is to identify its matched GEN description among $N$ candidates.

To formulate this as a classification problem, consider a set of GEN candidates $\{\theta_1,\ldots,\theta_N\}$, where the matched GEN description occupies a randomly chosen position $I\in\{1,\ldots,N\}$. The matched pair $(x,\theta_I)$ is drawn from the joint distribution $p(x,\theta)$, while the remaining $N-1$ GEN candidates are drawn independently from the marginal distribution $p(\theta)$. The joint probability density for the inputs and the matched index $I=i$ is therefore
\begin{equation}
    p(I=i,x,\theta_1,\ldots,\theta_N)
    =\frac{1}{N}p(x,\theta_i)
    \prod_{j\ne i}p(\theta_j).
\end{equation}
The conditional probability that the $i$-th GEN candidate is the matched one can then be obtained by Bayes' rule,
\begin{equation}
    p(I=i\mid x,\theta_1,\ldots,\theta_N) = \frac{p(x,\theta_i)\prod_{j\ne i}p(\theta_j)} {\sum_{k=1}^{N}p(x,\theta_k)\prod_{j\ne k}p(\theta_j)} = \frac{p(\theta_i\mid x)/p(\theta_i)} {\sum_{k=1}^{N}p(\theta_k\mid x)/p(\theta_k)}.
\label{eq:app_matching_posterior}
\end{equation}
In the last step, we have divided the numerator and denominator by the common factor $p(x)\prod_{j=1}^{N}p(\theta_j)$.

On the other hand, the probability assigned to the $i$-th candidate by the contrastive model is
\begin{equation}
    q(I=i\mid x,\theta_1,\ldots,\theta_N)
    =\frac{e^{S(x,\theta_i)}}{\sum_{k=1}^{N}e^{S(x,\theta_k)}}.
\end{equation}
The row-wise contrastive loss is precisely the cross-entropy loss for identifying the matched index $I$.

Following the argument in Appendix~\ref{app:classifier}, the expected row-wise cross-entropy is minimized when the predicted probability agrees with the true conditional probability in Eq.~\eqref{eq:app_matching_posterior}. For any two candidates $\theta_i$ and $\theta_j$ with non-zero matching probabilities, this implies
\begin{equation}
    \frac{e^{S^*(x,\theta_i)}}{e^{S^*(x,\theta_j)}}
    =
    \frac{p(\theta_i\mid x)/p(\theta_i)}
    {p(\theta_j\mid x)/p(\theta_j)}.
\end{equation}
Since the candidates are drawn from the training distribution, the optimal score must therefore take the form
\begin{equation}
    S^*_{\rm row}(x,\theta)
    =\log\frac{p(\theta\mid x)}{p(\theta)}
    +C_{\rm row}(x),
\label{eq:app_matching_row}
\end{equation}
where the offset $C_{\rm row}(x)$ is independent of the GEN candidate $\theta$. Note that this result does not require taking the large-batch limit, as mentioned in the text. In fact, the derivation holds for any $N\geq2$.

The same argument can be applied to the GEN-to-RECO matching direction, corresponding to the column-wise cross-entropy of the score matrix. In this case, the GEN input $\theta$ is held fixed, and the model is trained to identify its matched RECO input among $N$ candidates. Interchanging the roles of $x$ and $\theta$ in the above derivation gives
\begin{equation}
    S^*_{\rm col}(x,\theta)
    =\log\frac{p(x\mid\theta)}{p(x)}
    +C_{\rm col}(\theta),
\label{eq:app_matching_col}
\end{equation}
where $C_{\rm col}(\theta)$ is independent of the RECO candidate $x$.

By Bayes' rule, the density ratios appearing in Eqs.~\eqref{eq:app_matching_row} and~\eqref{eq:app_matching_col} are identical,
\begin{equation}
    \frac{p(\theta\mid x)}{p(\theta)}
    =\frac{p(x\mid\theta)}{p(x)}
    =\frac{p(x,\theta)}{p(x)p(\theta)}.
\end{equation}
Consequently, both the row- and column-wise losses can be minimized simultaneously by a single matching score,
\begin{equation}
    S_0^*(x,\theta)
    =\log\frac{p(x,\theta)}{p(x)p(\theta)}+C,
\end{equation}
where $C$ is a common constant. While either matching direction alone allows an input-dependent offset, the simultaneous minimization of both directions thus requires $C_{\rm row}(x)=C_{\rm col}(\theta)$. This reduces the freedom to a common constant.
We thus recover Eq.~\eqref{eq:contrastiveoptimum}, i.e., the optimal matching score is the logarithm of the likelihood ratio between the hypothesis that $x$ and $\theta$ form a matched pair and the hypothesis that they are drawn independently from their respective marginal distributions, up to a common offset.

\subsection{Optimal matching scores for uniform within-class matching}
\label{app:classblock}

We now consider the uniform within-class matching objective ($s=1$ in Eq.~\eqref{eq:target}) in the large-batch limit ($N\to\infty$). In this limit, the positive GEN--RECO pairs can be interpreted as independent draws within a common class. This motivates the introduction of an effective joint distribution,
\begin{equation}
    p_{\rm wc}(x,\theta) = \sum_{c=1}^{K}\pi_c\,p(x\mid c)p(\theta\mid c).
    \label{eq:app_classblock_joint}
\end{equation}
This distribution retains the class-level correlations between $x$ and $\theta$ but removes their correlations at fixed class label. By construction, its marginal distributions coincide with those of the original training distribution, $p_{\rm wc}(x)=p(x)$ and $p_{\rm wc}(\theta)=p(\theta)$.

To see how this distribution arises from the contrastive objective, consider a RECO anchor $x_i=x$ with class label $y_i=c$. Its row-wise loss in Eq.~\eqref{eq:contrastive} can be written as
\begin{equation}
    \ell_{{\rm row},i}-\log N = \log\left[\frac{1}{N}\sum_{k=1}^{N}e^{S(x,\theta_k)}\right] -\frac{1}{n_c}\sum_{j:\,y_j=c}S(x,\theta_j).
    \label{eq:app_classblock_rowloss}
\end{equation}
For an independently sampled batch, the law of large numbers implies that, as $N\to\infty$, the two sample averages approach expectations over $p(\theta)$ and $p(\theta\mid c)$, respectively. In particular, since $n_c/N\to\pi_c>0$, the contribution of the originally matched GEN description vanishes in the within-class average. Averaging over the anchors, assuming convergence of the corresponding expectations, we obtain the limiting row-wise loss (up to an additive constant),
\begin{equation}
    \mathcal{L}_{{\rm row},\infty} = \mathbb{E}_{p(x)}\left[\log\int p(\theta)e^{S(x,\theta)}\,\mathrm{d}\theta\right] -\mathbb{E}_{p_{\rm wc}(x,\theta)}\left[S(x,\theta)\right].
    \label{eq:app_classblock_rowlimit}
\end{equation}

To find its minimum, we introduce the model conditional distribution
\begin{equation}
    q_S(\theta\mid x) = \frac{p(\theta)e^{S(x,\theta)}}{\int p(\theta')e^{S(x,\theta')}\,\mathrm{d}\theta'}.
    \label{eq:app_classblock_modeldensity}
\end{equation}
Using $p_{\rm wc}(x)=p(x)$, the limiting row-wise loss can be rewritten as
\begin{equation}
    \mathcal{L}_{{\rm row},\infty} = \mathbb{E}_{p(x)}\left[D_{\rm KL}\big(p_{\rm wc}(\theta\mid x)\,\Vert\,q_S(\theta\mid x)\big)\right] +\mathrm{const.},
\end{equation}
where the additive constant is independent of $S$. Following the argument in Appendix~\ref{app:classifier}, the minimum is attained when $q_S(\theta\mid x)=p_{\rm wc}(\theta\mid x)$. The column-wise loss is minimized analogously, with the roles of $x$ and $\theta$ interchanged. Since $p_{\rm wc}$ shares both marginals with the original training distribution, both losses are minimized simultaneously by the score
\begin{equation}
    S_{\rm wc}^*(x,\theta) = \log\frac{p_{\rm wc}(x,\theta)}{p(x)p(\theta)}+C,
    \label{eq:app_classblock_ratio}
\end{equation}
where $C$ is a common constant, as in Appendix~\ref{app:matching}.

Using the definition of $p_{\rm wc}$ and Bayes' rule, the density ratio can be expressed entirely in terms of class probabilities,
\begin{equation}
    \frac{p_{\rm wc}(x,\theta)}{p(x)p(\theta)} =\sum_{c=1}^{K}\frac{\pi_c\,p(x\mid c)p(\theta\mid c)}{p(x)p(\theta)} =\sum_{c=1}^{K}\frac{p(c\mid x)p(c\mid\theta)}{\pi_c}.
    \label{eq:app_classblock_generalratio}
\end{equation}
If the class label is uniquely determined by the GEN description, as assumed in Sec.~\ref{sec:theory}, then $p(c\mid\theta)=\delta_{c,y(\theta)}$, and the optimal score reduces to
\begin{equation}
    S_{\rm wc}^*(x,\theta) = \log\frac{p(y(\theta)\mid x)}{\pi_{y(\theta)}}+C,
\end{equation}
which recovers Eq.~\eqref{eq:classblockoptimum}.

%%% ================================================== %%%
\section{Experimental details}
\label{app:experiments}

\subsection{Sophon and Sophon++ pretraining}
\label{app:pretraining}

Both models are trained on the 188 JetClass-II categories. The training, validation, and test sets are assigned by source shard, with approximately 80\% of the training--validation pool assigned to training. Jets are selected in $200<p_{\rm T}<2500$~GeV and $20<m_{\rm SD}<500$~GeV. We follow the sampling-based reweighting of Ref.~\cite{Li:2024htp}. Jet acceptance probabilities are taken from two-dimensional histograms in $p_{\rm T}$ and $m_{\rm SD}$, with approximately logarithmic $p_{\rm T}$ bins and 10~GeV mass bins. The histograms are defined for 30 groups of labels, merging channels that differ only in quark flavor and combining the 27 QCD categories for reweighting. The classification and contrastive targets still use the 188 individual labels.

The RECO encoders use the same constituent features, retaining up to 128 particles per jet as described in Sec.~\ref{sec:method}. The particle-feature embedding has widths $(128,512,128)$ and the pairwise embedding has widths $(64,64,64,8)$. The RECO transformer uses 8 particle-attention blocks and two class-attention blocks per aggregation branch, with 8 attention heads. The Sophon and Sophon++ classification branches use a $128\to512\to188$ classifier. The full GEN encoder uses up to 20 particles, with particle-feature widths $(64,64,64)$ and pairwise widths $(32,32,32,4)$. It uses four particle-attention blocks and two class-attention blocks, with four attention heads. The contrastive projection heads have widths $128\to512\to512\to512\to512$ on the RECO side and $64\to256\to512$ on the GEN side. Hidden layers of the classification and projection heads use ReLU and dropout of 0.1. The contrastive loss acts on the $\ell_2$-normalized projections.

Sophon uses only the classification loss. All Sophon++ variants use weights of $1$ and $0.5$ for the classification and contrastive losses, respectively. The contrastive score matrix is computed within each GPU, using 2048 matched pairs per GPU.

\paragraph*{Sophon++ variants.}
The three full-GEN variants use the same particle-level GEN inputs and change the contrastive targets in Eq.~\eqref{eq:target}. At $s=0$, only the matched RECO--GEN pair is positive. At $s=0.4$, the nominal setting, each other same-class pair has a weight of 0.4 relative to the matched pair before normalization. At $s=1$, the target weight is uniform over all same-class pairs, including the matched pair. The GEN label-only variant uses $s=0$ and replaces the particle-level GEN encoder with a learned 64-dimensional lookup embedding for each of the 188 class labels. The class embedding is passed through the same $64\to256\to512$ projection head, so all GEN examples of a given class share a single projected vector. The RECO architecture is shared by all four variants.

The full-GEN $s=0$ variant is trained for 320 epochs. Sophon and the other three Sophon++ variants are trained for 160 epochs. The 160-epoch Sophon baseline doubles the 80-epoch schedule reported in Ref.~\cite{Li:2024htp}. Each epoch samples 10.24~M jets. The initial learning rates for Sophon and Sophon++ are $3\times10^{-3}$ and $5\times10^{-3}$, respectively. We use Ranger with RAdam parameters $\beta_1=0.95$, $\beta_2=0.999$ and $\epsilon=10^{-5}$, and Lookahead parameters $k=6$ and $\alpha=0.5$. In the flat-then-decay schedule, the learning rate is held at its initial value for the first 70\% of training and then decays geometrically at epoch boundaries to 1\% of its initial value. For runs with model selection, the checkpoint is taken from the epoch with the best validation performance.

\subsection{Recovering classification and tagging from Sophon++'s contrastive representations}
\label{app:recovery}

\paragraph*{Classification from a frozen representation.}
For Table~\ref{tab:classification}, the first two rows use the original 188-class classification heads. For the third row, we freeze the nominal Sophon++ RECO encoder, extract the 128-dimensional contrastive vector before the projection head, and train a new $128\to512\to188$ classifier with ReLU and dropout of 0.1 in the hidden layer. The classifier is trained with cross-entropy using the JetClass-II training split. We run 20 epochs with Ranger, with the flat-then-decay schedule mentioned above, a batch size of 1024 and an initial learning rate of $10^{-3}$. Each epoch samples 1.024~M training jets. Accuracy and classification cross-entropy are evaluated on the JetClass-II validation split.

\paragraph*{Tagging directly from matching scores.}
For Fig.~\ref{fig:recovery}, the Sophon discriminant is obtained from the original class probabilities. For the GEN label-only model, each class is represented by the normalized projection of its learned label embedding. For full GEN with $s=1$, we average the unit-normalized GEN projections within each class using up to 8192 validation jets per class, and then normalize the resulting mean. We compare unit class weights with the training-prior weights in Eq.~\eqref{eq:composite}, using the same inverse temperature $1/0.07$ for both contrastive models. All 27 QCD categories enter the background sum. The same test jets are scored by each model. The $X\to b\bar b$ ROC uses 330\,k signal jets and 3.6~M inclusive QCD jets. The $X\to c\bar c$ and $X\to q\bar q$ comparisons use the same procedure and QCD sample.

\subsection{Downstream tagging with frozen representations}
\label{app:downstream}

For single-branch readouts, we use the 128-dimensional RECO vector before the classification head or the contrastive projection head. In the joint Sophon++ representation, the two vectors are concatenated to form a 256-dimensional input. The RECO encoders are kept frozen during training of the downstream classifiers. The Sophon++ model-variant comparisons in Table~\ref{tab:downstream} use the contrastive vector from each variant in Appendix~\ref{app:pretraining} with the same downstream protocol.

For the full-sample $X\to WW^{(*)}$ and $W$-charge experiments, the readouts use ReLU and dropout of 0.1 in each hidden layer. We train them for 20 epochs using cross-entropy, Ranger and the aforementioned flat-then-decay schedule, with batch size 2048 and initial learning rate $10^{-3}$. We use 1000 training batches per epoch for $X\to WW^{(*)}$ and 5000 for $W$ charge, with 2500 validation batches per epoch for both tasks. Test signal accuracy is the fraction of signal jets correctly assigned by the largest score among signal classes. Each selected test jet has equal weight. For each signal class $c$, we restrict the test sample to that class and QCD, order the jets using $s_c/(s_c+s_{\rm QCD})$, and interpolate the inverse QCD efficiency as a function of signal efficiency at $\epsilon_c=0.5$. For the full-sample and sample-size comparisons, we report the mean and sample standard deviation over five independent training seeds.

\paragraph*{Angular substructure.}
We select JetClass-II $X\to b\bar b$ jets with the same $p_{\rm T}$ and $m_{\rm SD}$ cuts as in pretraining. The truth target is the separation of the two GEN decay products, $\Delta R_{bb}=\sqrt{(\Delta\eta_{bb})^2+(\Delta\phi_{bb})^2}$, with $\Delta\phi_{bb}$ wrapped to $[-\pi,\pi)$. The ten classes are defined by edges at $0,0.1,\ldots,0.9,\infty$. The samples come from 200 training, 50 validation and 50 test shards of the JetClass-II two-prong sample. We compare the Sophon classification representation with the nominal Sophon++ contrastive representation and train ten-output readouts with cross-entropy, Ranger, a batch size of 1024 and an initial learning rate of $10^{-3}$. The ten-class accuracy is averaged over five runs.

\paragraph*{$X\to WW^{(*)}$ configurations.}
The dedicated signal samples have nominal $m_W/m_X$ of $0.2$, $0.4$, $0.6432$ and $0.8$. We use inclusive JetClass-II QCD as the fifth class. The training set uses 64 shards per signal configuration and 56 QCD shards. The validation and test sets each use 16 shards per signal configuration and 14 QCD shards, disjoint from the training set and from each other. After the pretraining kinematic cuts, the training set contains 1.34~M, 1.47~M, 1.46~M and 1.44~M signal jets for the four mass ratios, respectively, and 2.89~M QCD jets. The training data are reweighted jointly in $p_{\rm T}$ and $m_{\rm SD}$ with relative class weights $1:1:1:1:2$ for the four signal classes and QCD. The five-output readout has hidden widths $(256,512,256)$.

\paragraph*{Hadronic $W$ charge.}
The sign of the GEN $W$-boson PDG identifier determines the $W^+$ and $W^-$ labels. The QCD class is again taken from JetClass-II. For the dedicated $W$ sample we use 64, 16 and 16 disjoint shards for training, validation and testing, with 56, 14 and 14 QCD shards, respectively. We require $200<p_{\rm T}<2500$~GeV and $m_{\rm SD}>0$. The selected training set contains 4.69~M $W^+$ jets, 4.73~M $W^-$ jets and 4.77~M QCD jets. The training samples are reweighted in $p_{\rm T}$ with relative class weights $1:1:2$ for $W^+$, $W^-$ and QCD. The three-output readout has hidden widths $(512,2048,512)$.

\subsection{Full fine-tuning}
\label{app:finetuning}

In the full-sample fine-tuning experiments in Table~\ref{tab:downstream}, the pretrained RECO encoder and the relevant aggregation branch are updated together with a newly initialized task head. We use the classification branch of Sophon and the contrastive branch of nominal Sophon++. The new heads have the same hidden widths and dropout as the corresponding frozen-representation runs in Appendix~\ref{app:downstream}. The optimization uses Ranger, 20 epochs and a batch size of 2048. For $X\to WW^{(*)}$, the encoder and head learning rates start at $2\times10^{-4}$ and $10^{-3}$, with 1000 training and 1250 validation batches per epoch. For $W$ charge, they start at $5\times10^{-4}$ and $10^{-3}$, with 5000 training and 2500 validation batches per epoch. The encoder learning rate is held fixed and the head uses the flat-then-decay schedule.

\subsection{Dependence on the downstream training sample size}
\label{app:sample_size}

For the upper panels of Fig.~\ref{fig:anomaly}, the subsets are taken from the full $X\to WW^{(*)}$ training split in Appendix~\ref{app:downstream}. Inclusion in the 0.1\%, 1\% and 10\% subsets is determined solely by each jet's entry index in its source shard before the kinematic selection. The 100\% setting comprises all 8.61~M training jets after the kinematic selection. The four settings share the same validation and test splits and training reweighting prescription.

\begin{table}[t]
\centering
\caption{Training sizes and schedules for the $X\to WW^{(*)}$ sample-size scan. The batch counts apply to both frozen representations and full fine-tuning. The per-size initial learning rates apply to the frozen-representation readouts.}
\label{tab:app_xww_scan}
\small
\begin{tabular}{@{}rrrr@{}}
\toprule
Fraction & Selected jets & Batches/epoch & Initial LR \\
\midrule
0.1\% & 8\,754 & 10 & $5\times10^{-3}$ \\
1\% & 86\,131 & 40 & $2\times10^{-3}$ \\
10\% & 860\,698 & 100 & $2\times10^{-3}$ \\
100\% & 8\,607\,674 & 1000 & $10^{-3}$ \\
\bottomrule
\end{tabular}
\end{table}

For the frozen runs, we use the five-class MLP from Appendix~\ref{app:downstream}. The average $\ell_2$ norm of the Sophon vector is about 16 times smaller than that of the nominal Sophon++ contrastive vector under the downstream training reweighting. We multiply the Sophon vector by 16 before the readout and use the Sophon++ vector at its native scale. For full fine-tuning in this scan, the new task head is a single $128\to5$ affine layer. The encoder and head start at learning rates $2\times10^{-3}$ and $10^{-2}$, respectively. The encoder learning rate stays fixed while the head follows the flat-then-decay schedule. Both modes use Ranger, batch size 2048, 20 epochs, and 2500 validation batches per epoch. Table~\ref{tab:app_xww_scan} gives the training batch counts. The plotted metrics use four-class signal accuracy and $\mathrm{Rej}_{50}$ for the $m_W/m_X=0.2$ signal against QCD.

\subsection{Idealized dijet anomaly detection}
\label{app:dijet_iad}

We use the simulated $W'\to W\phi\to WWW\to6q$ signal and the SM backgrounds described in Sec.~\ref{sec:anomaly}. The signal region is $2500\leq m_{JJ}<3100$~GeV. We use independent SM samples for training and testing, each corresponding to an integrated luminosity of 40~fb$^{-1}$. We define $N_S$ as the nominal signal yield in this region at 40~fb$^{-1}$ before applying the classifier selection.

Following the IAD setup of Ref.~\cite{Li:2024htp}, we split the training background by event-number parity. Odd-numbered events form the pure-background class, and even-numbered events provide the background component of the mixed class. Each half corresponds to 20~fb$^{-1}$. For each $N_S$, we inject approximately $N_S/2$ signal events into the mixed class. The seed determines which simulated signal events are injected, with the same background events used across seeds.

The event input is built from the 128-dimensional latent vector of each of the two jets. Each vector passes through the same frozen $128\to512$ affine layer and ReLU, using the pretrained first classification-head layer for Sophon and the first contrastive projection-head layer for Sophon++. The two activated vectors are averaged and multiplied by a fixed scalar before a trainable $512\to64\to2$ MLP with a ReLU hidden layer. We compare the unscaled Sophon reproduction (used for reproducing Ref.~\cite{Li:2024htp}), latent-rescaled Sophon and nominal Sophon++. For latent-rescaled Sophon, we use a scale factor of $29.1$. We obtain this factor by dividing the RMS $\ell_2$ norm of the pooled Sophon++ vectors by that of the pooled Sophon vectors, using the same 165~k pure SM background events from the training sample. The other two settings use a scalar of one.

For each value of $N_S$ shown in the lower panel of Fig.~\ref{fig:anomaly}, we repeat the training with 20 seeds to reduce fluctuations in the estimated mean (note, Ref.~\cite{Li:2024htp} used 5 seeds per point). For each seed, we train an ensemble of 20 independently initialized MLPs using the same optimization schedule as in Ref.~\cite{Li:2024htp}. We use cross-entropy and Ranger with a constant learning rate of $10^{-3}$ for one epoch of 500 batches of 10\,000 events. The event score is the ensemble mean of the mixed-class softmax probabilities.

We evaluate each classifier on the full, independent test sample. The expected background yield $B_0$ is the SM event count in its signal region. We apply a common weight to the simulated signal events according to the chosen $N_S$ to obtain the preselection signal yield $S_0$ for 40~fb$^{-1}$. At a given classifier threshold, the expected passing counts are $S=\epsilon_S S_0$ and $B=\epsilon_B B_0$, where $\epsilon_S$ and $\epsilon_B$ are the signal and background efficiencies measured on the test sample.

We evaluate the background-only Poisson likelihood ratio at the Asimov count $S+B$, treating $B$ as known. This gives the expected discovery significance
\begin{equation}
    Z(S,B)=\sqrt{2\big[(S+B)\log(1+S/B)-S\big]}.
\end{equation}
The reference significance $Z_0=Z(S_0,B_0)$ is evaluated before applying the classifier threshold. For each seed, we maximize $Z$ over thresholds with $\epsilon_B>10^{-4}$ as in Eq.~\eqref{eq:significance_improvement}. The lower horizontal axis of Fig.~\ref{fig:anomaly} gives $N_S$, and the upper axis gives the corresponding $Z_0$. The $5\sigma$ contour shows the required improvement $5/Z_0$.

The points and error bars show the mean and population standard deviation of $Z_{\max}/Z_0$ across seeds. The mean curves vary smoothly with $N_S$, with substantial seed-to-seed spread at low $N_S$. With few injected events, changing which events are selected changes how the mixed sample covers the signal phase space. We expect these fluctuations in signal composition to be a major source of the spread at low $N_S$.